\documentclass[11pt,a4paper]{article}
\usepackage[margin=1in]{geometry}
\usepackage[T1]{fontenc}
\usepackage{lmodern}
\usepackage[round,authoryear]{natbib}
\usepackage{microtype}
\usepackage{graphicx}
\usepackage{booktabs}
\usepackage{amsmath,amssymb,mathtools,amsthm}
\usepackage[hidelinks]{hyperref}
\usepackage{caption}
\hypersetup{pdftitle={QCeNN-Laya: Towards Quantum-Native Decision Intelligence},
  pdfauthor={Vahid Tavakkoli, Kabeh Mohsenzadegan, Kyandoghere Kyamakya},
  pdfsubject={Research preprint: quantum machine learning and typed decision models}}
\usepackage{tikz}
\usetikzlibrary{arrows.meta,positioning,fit,calc}
\usepackage{pgfplots}
\pgfplotsset{compat=1.18}
\newtheorem{proposition}{Proposition}
\newcommand{\qc}{\textsc{QCeNN-Laya}}
\newcommand{\TV}{\operatorname{TV}}
\newcommand{\R}{\mathbb{R}}
\newcommand{\E}{\mathbb{E}}
\newcommand{\Prb}{\mathbb{P}}
\definecolor{navy}{HTML}{153C66}
\definecolor{teal}{HTML}{147D83}
\definecolor{orange}{HTML}{B66D25}
\title{\textbf{QCeNN-Laya: Towards Quantum-Native\\Decision Intelligence}}
\author{Vahid Tavakkoli\thanks{Correspondence: \href{mailto:Vahid.Tavakkoli@aau.at}{Vahid.Tavakkoli@aau.at}},\quad Kabeh Mohsenzadegan,\quad Kyandoghere Kyamakya\\[8pt]
\normalsize Institute of Smart Systems Technologies, University of Klagenfurt\\
\normalsize Klagenfurt am W\"orthersee, Austria}
\date{December 11, 2026}
\begin{document}
\maketitle
\begin{abstract}
Deploying pretrained intelligence on near-term quantum processors calls for interfaces whose outputs can be recovered from a small measured register. We introduce \qc{}, a schema-aware quantum decision architecture combining deterministic lexical encoding, local parity cells and coherent prefix routing to support binary, categorical and ordinal decisions. Its conditional Born law enables closed-form probability-to-angle inversion, weighted ridge distillation without dense statevector training, and explicit guarantees on legal outputs and reachable distributions; a new analytical characterization identifies the best attainable target distribution for fixed cell visibilities. In simulator experiments, a 24-qubit student with 513 classical angle-map coefficients achieved 70/300 correct multiple-choice decisions (23.3\%) versus 84/300 (28.0\%) for the 421M-parameter Laya teacher and 66/300 (22.0\%) for a matched logistic student (paired $p=0.523$); separate typed-decision pilots achieved 64.4\% and 65.0\% teacher agreement, below their quality gate. The fixed-gate supervised variant provides a second, more restrictive implementation with weaker preliminary accuracy. Together, these results establish a simulator-level construction and resource-accounting framework for teacher-independent quantum decision circuits, not yet practical deployment or quantum advantage.
\end{abstract}
\noindent\textbf{Keywords:} Quantum machine learning; knowledge distillation; decision models; quantum circuits; NISQ.

\section{Introduction}
A route towards practical quantum artificial intelligence need not start by reproducing an entire neural network. Near-term quantum processors impose constraints on width, native gate count, readout and sampling \citep{preskill18,bharti22,cerezo22}; transferring a task interface instead of an entire parameter tensor offers a different design objective. We study whether the structured output distribution of a pretrained decision model can be represented by an executable, auditable quantum circuit with a small terminal register.

Pretrained typed decision systems map textual states and questions to distributions over admissible answers. Unlike autoregressive generation, their output cardinality is specified by a schema. This makes them a natural first step toward quantum-executable AI for routing, triage, classification and scoring. Laya Typed-Decisions \citep{laya26}, a 421-million-parameter non-autoregressive model based on ModernBERT \citep{warner24}, provides the reference interface. The aim is to approximate its behavior rather than duplicate its Transformer layers or retain its neural encoder at inference.

\qc{} combines local parity cells with a coherent, schema-constrained binary answer tree. The design has two realizations: a distillation variant with an input-dependent learned classical angle map and a more restrictive fixed-gate variant with deterministic input encoding and frozen gate parameters. Both produce the answer distribution from terminal measurements and omit the original teacher at inference. The closed-form Born law allows fitting and verification on conventional computers before targeting a quantum processor. This separates interface feasibility, behavior retention and device-level utility rather than equating circuit execution with advantage \citep{schuld22,bowles24}.

Our contributions are: (i) a typed quantum decision architecture integrating local parity modulation, coherent prefix routing and in-circuit legal-label masking; (ii) an exact conditional Born law, analytical inversion and target-reachability characterization that connect distillation to gate parameters; and (iii) a simulator-level feasibility study with paired matched-budget comparisons, shot and gate accounting, and a concrete physical-device validation protocol. The innovation lies in the composition and learning interface, not in new elementary gates. We view this as a first stage toward resource-aware quantum AI, with generative interfaces a subsequent research problem.

\section{Related Work}
\paragraph{Quantum learning models.}
Quantum feature maps and kernel methods embed classical inputs into Hilbert spaces, with benefits that depend on the task and the information available to classical learners \citep{havlicek19,schuld19,huang21data,liu21}. Strong results in learning from quantum experiments \citep{huang22} do not automatically apply to natural-language inputs, which originate in a classical domain. Variational circuits provide a trainable alternative \citep{mitarai18,benedetti19,abbas21}; their representation depends on the encoding spectrum, circuit structure and available parameters \citep{schuld21,perez20,haug21,jerbi23}. Bounds and empirical studies on generalization emphasize that small training samples and circuit complexity must be considered together \citep{caro22}. The present architecture uses a restricted real-valued gate family rather than a general hardware-efficient ansatz.

\paragraph{Structured architectures and trainability.}
Hierarchical classifiers and quantum convolutional networks employ locality and structured transformations to constrain resources \citep{grant18,cong19,hur22,rahman26}. Their use motivates the local parity cells in \qc{}, although the implemented answer tree is not a quantum convolutional network with pooling in the conventional sense. Deep or highly expressive circuits may suffer from vanishing gradients \citep{mcclean18,cerezobp21,wang21noise,holmes22}; structured objectives and circuits can mitigate some trainability problems \citep{pesah21,larocca25}. Avoiding such landscapes does not establish a computational separation: recent work connects trainability to classical simulability and identifies further optimization obstacles \citep{cerezosim25,anschuetz22}. Rather than rely on general variational optimization, the present circuit admits an analytic marginal law.

\paragraph{Classical-to-quantum transfer and text.}
Prior work includes transfer learning with classical feature extractors and quantum heads \citep{mari20}, distributed or hybrid distillation \citep{li24,oh25,barbato26}, and training deep quantum networks \citep{beer20}. Quantum natural language processing has demonstrated compositional sentence models on physical devices \citep{lorenz23}. These approaches differ from the current objective of approximating a pretrained typed decision distribution with a restricted readout register. The distinction between fixed lexical encoding and trained classical feature binding is made explicit here; an input-dependent learned classical map is not equivalent to moving all learned decision computation into quantum gates.

\paragraph{Evaluation and hardware.}
Comparisons require task-aligned classical models, not only parameter counting \citep{bowles24,schuld22}. Classical simulation through matrix product states or tensor networks is effective for certain low-entanglement circuits \citep{vidal03,markov08,scholl11}. Circuit synthesis and multiplexed rotations likewise introduce a gate cost that can exceed the nominal width budget \citep{mottonen05,shende06,iten16}. Deployment must account for routing, noise and readout mitigation \citep{endo21,cai23,nation21}. Recent studies investigate the resource/quality trade-off \citep{jaeger26,rodriguez26,fan26}. \qc{} uses exact marginals for transparent training and verification, but reserves the device-level claim for an actual physical experiment.

\section{Problem Formulation}
Let $x=(s,q)$ denote a text state $s$ and a typed question $q$. The schema defines an ordered legal label set $\mathcal{Y}_q=\{0,\ldots,K-1\}$ with $K\geq2$. A fixed teacher $T$ returns $t(y\mid x)$ on this set. A student provides a conditional distribution $p_\theta(y\mid x)$, with optional supervision by a benchmark label $y^*$ or soft benchmark distribution $g$. The target may be a mixture
\begin{equation}
 d(y\mid x)=\lambda t(y\mid x)+(1-\lambda)g(y\mid x).
 \label{eq:target}
\end{equation}
The value of $\lambda$ and the nature of $g$ depend on the experiment. When $g=\delta_{y^*}$, the objective combines teacher imitation and hard-label fitting; when $g$ is teacher-generated, agreement with it cannot be interpreted as independent human judgment.

A binary question uses $K=2$. A categorical question uses a finite list of labels, and an ordinal question associates legal indices with ordered score levels. The same probability interface supports a mode $\hat y=\arg\max_y p_\theta(y\mid x)$ and the expected ordinal score $\sum_y yp_\theta(y\mid x)$. In the measured implementation a tied maximum abstains rather than receiving arbitrary tie-breaking credit. The system is evaluated separately for teacher agreement, gold accuracy and distributional discrepancy. High agreement is not sufficient for accuracy, particularly when teacher and gold disagree.

The ideal hardware contract comprises $n$ logical qubits, a circuit $U_\theta(x)$ from a supported gate family, and $b=\lceil\log_2 K\rceil$ measured output bits. The observed answer distribution is
\begin{equation}
 p_\theta(y\mid x)=\langle 0^n|U_\theta^\dagger(x)\Pi_y U_\theta(x)|0^n\rangle,
\end{equation}
where $\Pi_y$ projects onto output code $y$ and traces out unmeasured memory wires. The goal is a legal, measurable distribution without invoking the original neural teacher at inference. The stronger fixed-gate variant additionally disallows learned classical angle predictors. Classical text encoding and measurement decoding remain necessary in both variants. Circuit width refers to logical wires, not the number of independent learnable features or fault-tolerant logical qubits.

\begin{figure}[htbp]
\centering
\resizebox{\linewidth}{!}{%
\begin{tikzpicture}[font=\small,>=Latex, node distance=5mm,
 blk/.style={draw=navy!75,rounded corners=2pt,align=center,minimum height=11mm,inner sep=5pt,fill=navy!5},
 qblk/.style={blk,draw=teal,fill=teal!8},arr/.style={->,thick,draw=navy!80},dasharr/.style={->,thick,dashed,draw=orange}]
\node[blk,minimum width=24mm] (input) {State $s$\\Question $q$};
\node[blk,right=7mm of input,minimum width=29mm] (enc) {Fixed lexical encoding\\+ angle binding$^{*}$};
\node[qblk,right=7mm of enc,minimum width=34mm] (cells) {1. $R_y$ encoding\\2. CX parity cells};
\node[qblk,right=7mm of cells,minimum width=34mm] (tree) {3. Prefix routing\\4. Legal parity rotation};
\node[blk,right=7mm of tree,minimum width=27mm] (out) {5. Terminal counts\\Legal decision};
\draw[arr] (input)--(enc);\draw[arr] (enc)--(cells);\draw[arr] (cells)--(tree);\draw[arr] (tree)--(out);
\node[blk,above=8mm of enc,minimum width=29mm,draw=orange,fill=orange!7] (teacher) {Training targets\\Teacher or labels};
\node[blk,right=7mm of teacher,minimum width=34mm,draw=orange,fill=orange!7] (fit) {Fit frozen offsets\\or angle map};
\draw[dasharr] (input.north) |- (teacher.west);\draw[dasharr] (teacher)--(fit);\draw[dasharr] (fit.south)--(cells.north);\draw[dasharr] (fit.east)-| (tree.north);
\node[draw=teal,densely dotted,rounded corners,fit=(cells)(tree),inner sep=3pt,label={[font=\footnotesize,text=teal]below:Quantum circuit: $n=24$--$32$ wires}] {};
\end{tikzpicture}}
\caption{Decision interface and training/inference boundary. Solid arrows indicate inference; dashed arrows denote offline fitting. In the fixed-gate core, learned parameters enter rotations directly; the distillation variant additionally evaluates a classical angle binder at inference. $^{*}$Angle binding is a learned classical host operation only for the distillation variant. The fixed-gate core uses benchmark labels, not teacher outputs.}
\label{fig:architecture}
\end{figure}
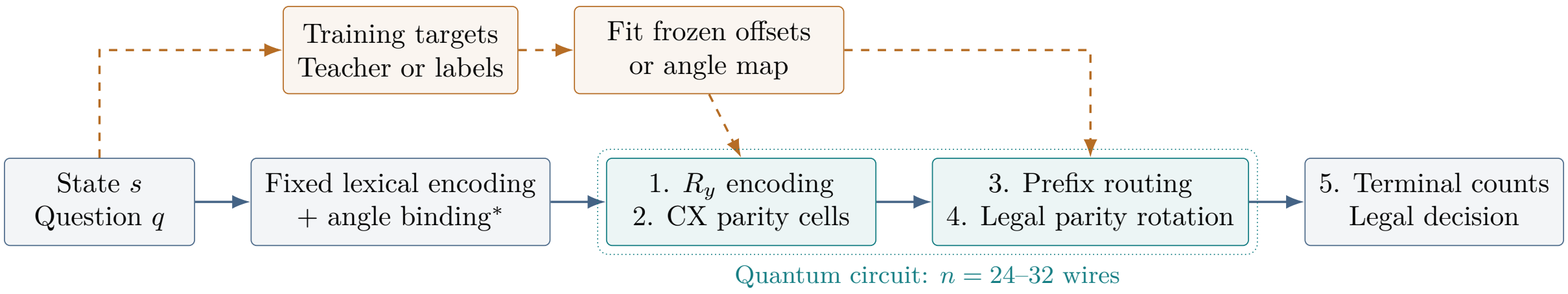

\section{Layerwise Quantum Architecture}
\subsection{Deterministic lexical representation}
The implementation serializes the input and question using canonical JSON, with a fixed signed hash of byte trigrams, lexical tokens and adjacent token pairs. The relative feature weights are $0.25$, $1$ and $0.7$. A hash coordinate is selected deterministically with a signed update. The aggregated vector $h\in\R^d$ is normalized by $\max(1,\|h\|_2)$. No trained tokenizer or embedding matrix is retained; the feature dimensionality is 128 for the fixed-gate core and 256 for the multiple-choice distillation variant. Overlength inputs are rejected rather than silently truncated. This preprocessing is efficient but loses contextual and semantic information through collisions, pooling and limited lexical interaction. It should not be confused with the contextual representation of the teacher.

Partition the $n-b$ memory wires into $b$ nonempty cells $C_0,\ldots,C_{b-1}$, with sizes as equal as possible. Let $B_j$ be the corresponding fold of lexical coordinates into wire $j$. For the fixed-gate core, the wire angle is
\begin{equation}
 a_j(x)=\pi\sum_{i\in B_j}h_i(x)+\eta_j,
 \label{eq:fixed}
\end{equation}
where $\eta_j$ is a learned offset. For the distillation variant, the bounded encoder is
\begin{equation}
 a_j(x)=0.16+0.40\tanh\!\left(\sum_{i\in B_j}h_i(x)\right).
 \label{eq:bounded}
\end{equation}
\textbf{Layer 1: quantum feature preparation.} Each memory wire starts in $|0\rangle$ and receives $R_y(a_j)$. \textbf{Layer 2: local parity interaction.} A CX chain computes cell parity on the final memory wire. Interleaved cell/output registers shorten logical distances. These are newly constructed student layers; they do not correspond to the teacher's individual neural layers.

\subsection{Prefix-controlled answer tree}
Index levels by $\ell\in\{0,\ldots,b-1\}$. A prefix $u\in\{0,\ldots,2^\ell-1\}$ identifies the contiguous descendant interval of a binary tree. The lower and upper children contain $L_{\ell u}$ and $H_{\ell u}$ legal labels, respectively. A branch is free when $H_{\ell u}>0$ and its parent is reachable; otherwise, the next answer bit is zero. Define the prior $\pi_{\ell u}=H_{\ell u}/(L_{\ell u}+H_{\ell u})$ for reachable nodes. Unreachable nodes are masked.

\begin{figure}[htbp]
\centering
\begin{tikzpicture}[font=\footnotesize,>=Latex,
 n/.style={draw=navy,rounded corners=2pt,minimum width=14mm,minimum height=6mm,fill=navy!5,align=center},
 l/.style={n,draw=teal,fill=teal!9}, bad/.style={n,draw=gray!70,fill=gray!8,text=gray},edge/.style={->,draw=navy,thick}]
\node[n] (root) at (0,0) {$p=1$};
\node[n] (a) at (-1.6,-1.05) {$u=0$};\node[n] (b) at (1.6,-1.05) {$u=1$};
\node[l] (aa) at (-2.4,-2.15) {00\\$y=0$};\node[l] (ab) at (-.8,-2.15) {01\\$y=1$};
\node[l] (ba) at (.8,-2.15) {10\\$y=2$};\node[bad] (bb) at (2.4,-2.15) {11\\masked};
\draw[edge] (root)--node[above left] {$1-r_0$}(a);\draw[edge] (root)--node[above right] {$r_0$}(b);
\draw[edge] (a)--node[left] {$1-r_{10}$}(aa);\draw[edge] (a)--node[right] {$r_{10}$}(ab);
\draw[edge] (b)--node[left] {$1$}(ba);\draw[dashed,gray,->] (b)--node[right] {$0$}(bb);
\end{tikzpicture}
\caption{Legal-label answer tree for three outcomes on two output wires. The memory parity and the prefix-controlled rotation set each free split. Masking prevents probability from entering code 11 in the ideal circuit.}
\label{fig:tree}
\end{figure}
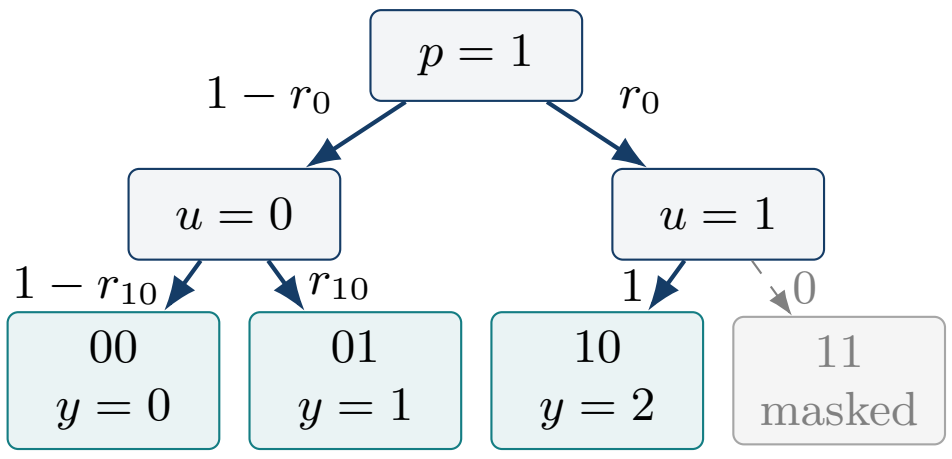

\textbf{Layer 3: coherent prefix routing.} A multiplexed $R_y(\theta_{\ell u})$ prepares the next answer wire conditional on earlier output bits. \textbf{Layer 4: parity-conditioned modulation and legality.} A second controlled $R_y(\pi)$ acts only for odd parity and a legal upper child. Masked branches disable both rotations. Layers 3--4 repeat for each decision level; the prefixes stay coherent without host feedback. \textbf{Layer 5: terminal readout.} Measurement decodes a big-endian legal label (Fig.~\ref{fig:tree}). Appendix~\ref{app:layers} specifies the gate composition.

\subsection{Conditional Born law}
The parity expectation of the cell is
\begin{equation}
 v_\ell(x)=\prod_{j\in C_\ell}\cos a_j(x).
 \label{eq:visibility}
\end{equation}
For a free branch the probability of a right split is
\begin{equation}
 r_{\ell u}(x)=\frac{1-v_\ell(x)\cos\theta_{\ell u}(x)}{2}.
 \label{eq:born}
\end{equation}
For masked branches, $r_{\ell u}=0$. Starting with $P_0(0)=1$, the recurrence is
\begin{align}
 P_{\ell+1}(2u)&=P_\ell(u)(1-r_{\ell u}),\\
 P_{\ell+1}(2u+1)&=P_\ell(u)r_{\ell u}.
\end{align}
The final probability is $P_b(y)$. The proof and a classical sampler are provided in Appendix~\ref{app:proof}.

\begin{proposition}[Exact evaluation and reachability]
\label{prop:exact}
For the stated disjoint-cell circuit family, legal leaf probabilities sum to one and can be evaluated exactly using $O(n+2^b)$ scalar operations after angle binding. At a free branch with visibility $v$, the set of attainable right probabilities is $[(1-|v|)/2,(1+|v|)/2]$.
\end{proposition}
The closed form permits exact predeployment auditing and a direct classical sampler. It also rules out an exponential sampling advantage for this gate family; our feasibility claim concerns an executable decision interface.

\section{Learning and Inference}
\subsection{Fixed-gate quantum decision core}
The fixed-gate variant is the stricter interpretation of teacher-free quantum decision inference. It uses Eq.~\eqref{eq:fixed} and
\begin{equation}
 \theta_{\ell u}=2\arcsin\sqrt{\pi_{\ell u}}+\beta_{\ell u},
\end{equation}
with a fixed learned $\beta_{\ell u}$ for each branch. The model stores $n-b$ encoder offsets and $2^b-1$ tree angles; masked angles can be inactive. A 24-wire model with four labels therefore allocates 25 scalar parameters. The 77-label case uses seven output wires and allocates 144 scalars at width 24. Parameter counts do not measure memory for the preprocessing, schema or circuit construction.

Training minimizes negative log likelihood of the hard labels using the analytic probability recurrence and Adam. The repository launcher considers widths 24, 28 and 32, chooses the checkpoint by validation NLL and uses the same width for a parameter-matched classical control. The control replaces Eq.~\eqref{eq:born} by a sigmoid of the prior logit, a learned offset and the mean of $\tanh(a_j)$ in the cell. The documented protocol evaluates typed decisions and three text-classification datasets (AG News, emotion and Banking77). In contrast to distillation, this core learns from labels; Laya is a separate comparator. A separate preliminary LRZ diagnostic is reported in Section~\ref{sec:fixedresults}; full paired reports are unavailable.

\subsection{Distillation via analytic angle inversion}
The earlier typed specialist and the multiple-choice student allow learned classical angle binding. For target distribution $d$ from Eq.~\eqref{eq:target}, let $m_{\ell u}$ be the target mass of a parent and $d^R_{\ell u}$ the upper-child mass. At a free branch with positive parent mass, the target right probability is $r^*=d^R_{\ell u}/m_{\ell u}$. The bounded encoder in Eq.~\eqref{eq:bounded} guarantees $v_\ell>0$. An attainable target angle is
\begin{equation}
 \theta^*=\arccos\!\left[\operatorname{clip}\!\left(\frac{1-2r^*}{v_\ell},-1,1\right)\right].
 \label{eq:invert}
\end{equation}
Clipping projects impossible branch probabilities to the reachable interval. As $v_\ell$ falls, more extreme teacher probabilities become unreachable. The derivative of the split with respect to the angle satisfies $|\partial r/\partial\theta|\leq|v_\ell|/2$. Consequently, a wide memory cell can simultaneously restrict confidence and suppress sensitivity. For equal memory angles $a$, $|v|=|\cos a|^{|C|}$, illustrating why adding qubits does not necessarily improve performance.

\begin{proposition}[Optimal attainable target at fixed visibility]
\label{prop:projection}
For a fixed input and fixed cell visibilities, assume every free-node rotation can be chosen independently. The minimum of $D_{\mathrm{KL}}(d\|p)$ over the resulting circuit distributions is
\begin{equation}
 \sum_{\ell,u:\,m_{\ell u}>0}^{\mathrm{free}} m_{\ell u}\,\mathrm{kl}(r^*_{\ell u}\|\bar r_{\ell u}),
 \label{eq:klfloor}
\end{equation}
where $\mathrm{kl}$ is binary KL divergence and $\bar r_{\ell u}$ is $r^*_{\ell u}$ clipped to $[(1-|v_\ell|)/2,(1+|v_\ell|)/2]$.
\end{proposition}
Thus Eq.~\eqref{eq:invert} solves the pointwise distribution projection for positive visibility, before fitting the shared angle map. The minimum is a representational floor at fixed encoding, not the achieved loss of ridge training; a shared or fixed angle map may incur additional error. The proof is in Appendix~\ref{app:projection}.

In the typed specialist, a separate weighted ridge model per live node maps fixed features to the desired angle. In FastEval, a single shared vector is fitted for all nodes. The question vector $h_q$ and option vectors $h_i$ are 256-dimensional normalized hashes; the option representation is $f_i=[h_i;8h_i\odot h_q]\in\R^{512}$. At a free node, $z_{\ell u}$ is the difference of the mean upper and lower child option vectors. The memory encoding uses $h_q+\frac{1}{K}\sum_i h_i$. With $a^0_{\ell u}$ the inverse-angle transform of the uniform legal-label prior, the predicted angle is
\begin{equation}
 \theta_{\ell u}(x)=\operatorname{clip}(a^0_{\ell u}+w^\top z_{\ell u}+c,0,\pi).
\end{equation}
The fit minimizes
\begin{equation}
 \sum_{x,\ell,u}m_{\ell u}(w^\top z_{\ell u}+c-\theta^*_{\ell u}+a^0_{\ell u})^2+\gamma\|w\|_2^2.
\end{equation}
The bias $c$ is not regularized. The validation procedure selects $\gamma\in\{0.01,0.1,1\}$ and the width using distributional cross-entropy. The corresponding classical student uses the same node features, target mixture, weights, fitting protocol and 513 coefficients, but substitutes a logit transform and logistic branch probability. It tunes the regularization independently at the chosen width. The comparison isolates two conditional link functions under the same feature and parameter budget; it does not isolate a computational quantum advantage because both functions admit exact classical evaluation.

\subsection{Measurement-only inference and audit}
After training, the teacher is not loaded by the frozen student. The fixed-gate model computes deterministic lexical angles and reads frozen gate offsets; the bound model computes fitted rotations on the host. A physical implementation can compile the same logical circuit and collect terminal bit strings. If $N_y$ denotes the observed count from $S$ shots, $\hat p_y=N_y/S$ is the measured probability. A mode and an optional expected score follow from these counts. Invalid codes and incomplete shot accounting are explicit failures in ideal simulation; device-level invalid codes must be measured and reported rather than silently dropped.

Analytic probabilities are used for gradient fitting and simulator consistency checks, not as the primary FastEval quantum prediction. The typed pilot uses a mathematically exact classical memory sampler and independently checks a subset of emitted circuits with Aer MPS. The fixed-gate and FastEval launchers use Aer for each measured prediction. Aer MPS relies on tensor-network representations, not a physical QPU. This distinction is essential for interpreting measurements and timing.

\section{Experimental Protocol}
\subsection{Teacher, datasets and splits}
The reference checkpoint is Laya Typed-Decisions (421M parameters) in the launcher. The teacher is an English non-autoregressive model, specialized for agent-trace observability, customer service, invoice processing and security incidents \citep{laya26,typed26}. Its specialized training history and limited language scope are relevant to the multilingual and general-knowledge test sets. The teacher's scores in this study are not intended as general Laya leaderboard values.

Three protocols are distinguished. \textbf{Typed pilot:} the default protocol uses 64 training, 12 validation and 8 test cases per workflow, with five decisions per case. A confirmation increases training to 240 cases per workflow and excludes the original test cases. The benchmark soft targets and available teacher distributions are mixed equally when both exist. In the fresh-data path only a subset is queried by the teacher. The unit of resampling is the case, stratified by workflow. \textbf{FastEval:} 384 ARC training examples and 64 held-out ARC validation examples \citep{clark18} provide a 50:50 mixture of hard labels and Laya probabilities. A frozen 24-qubit student is tested on 50 items each from MMLU-Pro, PIQA, German MMMLU, MMLU-Redux (valid subset), C-Eval and SuperGPQA \citep{hendrycks21,wang24,bisk20,gema25,huang23,supergpqa25}. The source adapters use seed 12345, shuffle answer options and check normalized question text against the training and validation pool. Full provenance requires the original cohort manifest and dataset revisions, not aggregate percentages alone.

\textbf{Fixed-gate core:} supervised training uses task-specific labels, validation NLL and 24/28/32 candidate widths; the typed split keeps cases intact, and each classification task selects 50 test items (50 distinct Banking77 intents). Typed decisions contribute 250 answers across 50 cases. Unlike the FastEval students, this core does not distill teacher probabilities during fitting. The six FastEval cohorts are out-of-domain diagnostics, not optimized specialist benchmarks.

\subsection{Metrics and baseline controls}
Gold accuracy counts a tie as incorrect. Teacher top-answer agreement and probability TV characterize behavior retention. For ordinal decisions, a distributional score is meaningful even if the mode is wrong. TV and multiclass Brier score are
\begin{align}
 \TV(p,t)&=\frac12\sum_y|p_y-t_y|,\\
 \operatorname{Brier}(p,y^*)&=\sum_y(p_y-\mathbf{1}_{y=y^*})^2.
\end{align}
Calibration is not inferred solely from top-answer accuracy; proper scoring and reliability analysis are required \citep{gneiting07,guo17,kull19,kumar19}. A prespecified typed quality gate requires a lower endpoint of the agreement interval of at least 0.80, teacher TV no more than 0.10, and TV improvement over the training prior. Simulator checks must also pass. The gate is used to distinguish successful execution from successful behavior transfer.

FastEval compares the teacher, the quantum-link student and the logistic-link student on identical items. Both students have the same number of coefficients and share training targets, features and candidate ridge penalties. A training prior is the baseline for the typed pilot; no additional MLP or transformer baseline was measured in the archived reference. A future benchmark should also include a sparse lexical linear model, a tuned small MLP, classical tree models and the exact analytic quantum-link surrogate, with separate accounting for feature preprocessing, angle binding, inference, and training cost.

\subsection{Implementation and resource accounting}
The repository provides separate scripts for the two studies and the fixed-gate protocol. The reference FastEval run used four CPU slots and Qiskit Aer MPS for the terminal circuits, $S=1024$ shots per item, a width chosen on validation and a fixed seed. The typed pilots likewise use 24 wires and 1024 draws per decision; the archived protocol audits up to 12 decisions using Aer. A GPU-equipped quantum simulation cluster supports teacher replicas and parallel fitting, while an independent CPU MPS pool can execute measurement circuits. No GPU speedup is inferred from the reference CPU timings. Qiskit and related toolkits enable circuit construction and simulator verification \citep{qiskit24,bro20}; hardware execution requires a validated backend adapter and calibration metadata. The available emulation environment is intended for benchmarking in preparation for a later access decision for a physical device.

\section{Results}
\subsection{Typed decision behavior retention}
Table~\ref{tab:pilot} reports the initial pilot and disjoint confirmation. Teacher agreement improves only from 64.4\% to 65.0\% even though the confirmation has a larger training budget. The intervals overlap substantially and the target coverage may differ between the cached and fresh-data paths; consequently the data do not establish an effect of training size. Both point estimates are above the training-prior comparator. Nevertheless, teacher TV remains around 0.19, nearly twice the 0.10 threshold. The confirmation explicitly reports \texttt{PILOT\_QUALITY\_FAILED}; both pilots fail the numerical quality requirements. Independent simulator checks are not equivalent to behavior retention.

\begin{table}[htbp]
\caption{Typed-decision pilot results. Intervals are reported case-bootstrap 95\% intervals. Each cohort contains 32 cases and 160 decisions.}
\label{tab:pilot}
\centering\small
\begin{tabular}{lrr}
\toprule
 & Initial & Confirmation\\
\midrule
Train cases &256&960\\
Agreement (count)&103/160&104/160\\
Agreement (\%)&64.4&65.0\\
95\% interval &56.3--71.9&56.9--72.5\\
Prior agreement (\%)&47.5&48.1\\
Teacher TV&0.186&0.187\\
Quality gate&Fail&Fail\\
\bottomrule
\end{tabular}
\end{table}

Each case contains five potentially dependent questions; case-bootstrap intervals avoid treating all 160 predictions as independent. The aggregate data do not establish workflow-specific behavior or successful teacher replacement.

\subsection{Multiple-choice transfer}
Table~\ref{tab:fast} presents the documented CPU reference run. The teacher answers 84 questions correctly, the quantum-link student 70 and the logistic control 66. Relative to the teacher's aggregate accuracy, the quantum student retains $70/84=83.3\%$. This ratio is not teacher agreement or knowledge retention in an information-theoretic sense. The absolute gap to the teacher is 4.67 percentage points, and the quantum student exceeds the logistic student by 1.33 points. Students tie on MMLU-Pro, PIQA and German MMMLU; the quantum student is marginally higher on the remaining three cohorts.

\begin{table}[htbp]
\caption{FastEval-50 gold accuracy (\%). Each row uses 50 identical questions for all three models. Bold indicates the largest row value, not significance.}
\label{tab:fast}
\centering\small
\begin{tabular}{lrrr}
\toprule
Dataset & Teacher & Quantum & Classical\\
\midrule
MMLU-Pro &\textbf{14}&12&12\\
PIQA &\textbf{60}&54&54\\
MMMLU-DE &30&\textbf{36}&\textbf{36}\\
MMLU-Redux-OK &\textbf{28}&14&12\\
C-Eval &\textbf{22}&16&12\\
SuperGPQA &\textbf{14}&8&6\\
\midrule
Total (correct)&\textbf{84}&70&66\\
Overall (\%)&\textbf{28.0}&23.3&22.0\\
\bottomrule
\end{tabular}
\end{table}

The paired comparison reports 13 questions answered correctly only by the quantum student and 9 only by the classical student. Thus, 57 are correct for both and 221 are incorrect for both. Conditional on the 22 discordant outcomes, an exact two-sided McNemar test \citep{mccard} gives $p=2\Prb[\mathrm{Binom}(22,1/2)\leq9]=0.523$. The difference cannot be distinguished from sampling variation in this cohort. A simple independent-item normal approximation to the paired difference yields a 95\% interval of roughly $[-1.73,4.39]$ percentage points; this is descriptive and assumes independent sampled questions. A larger stratified benchmark with repeated fitting seeds is required for a meaningful equivalence or superiority test. The results should not be interpreted as a full-benchmark score, a robust generalization estimate or evidence of quantum advantage.

\subsection{Fixed-gate LRZ diagnostic}\label{sec:fixedresults}
The operator's terminal summary for the independent fixed-gate run reports the four accuracies in Table~\ref{tab:fixed}. All predictions use terminal Aer measurements, with a configured 1,024 shots per decision. The 400 decisions imply 409,600 nominal shots if all requested circuits completed. The full paired teacher/control predictions, selected widths, Brier scores and resource receipts are unavailable. These preliminary aggregate observations are not a paired comparison or a quality-gate pass. AG News exceeds its uniform 25\% reference; Emotion is below its 16.7\% uniform reference. Banking77 is near the low-accuracy regime despite its broad label coverage. The restricted encoder and gate family require substantial improvement.

\begin{table}[htbp]
\caption{Preliminary LRZ fixed-gate results; operator terminal summary, not independently replicated. Each task contains 50 cases.}
\label{tab:fixed}
\centering\small
\begin{tabular}{lrr}
\toprule
Task & Correct / decisions & Accuracy (\%)\\
\midrule
Typed Decisions &101/250&40.4\\
AG News &19/50&38.0\\
DAIR Emotion &7/50&14.0\\
Banking77 &2/50&4.0\\
\bottomrule
\end{tabular}
\end{table}

\subsection{Execution and diagnostic cost}
The FastEval run uses 300 terminal circuits and 307,200 shots in total. The archived wall times are 87.3 s for data loading, 530.6 s for teacher inference and encoding, 0.60 s for student fitting and freezing, and 21.0 s for measured evaluation. The measured evaluation averages 0.070 s per question across the parallel CPU pool, including host and simulator work. This is throughput accounting, not isolated single-query latency or QPU time. The typed pilot reports preparation, fit and evaluation times of 365.27, 0.082 and 0.599 s; the confirmation reports 609.52, 0.255 and 0.713 s. These latter timings use the analytic sampler path with subset Aer audits and must not be directly compared with per-item Aer evaluation.

The bounded output semantics are the primary positive result; compactness does not establish an advantage when a classical predictor evaluates the same law.

\section{From Emulation to Physical QPUs}
\subsection{Width is not a sufficient resource measure}
A logical circuit with $n$ wires, $b$ output bits and full unoptimized uniformly controlled rotation synthesis admits the gate counts
\begin{align}
 N_{R_y}&=(n-b)+3(2^b-1),\\
 N_{\mathrm{CX}}&=(n-2b)+3(2^b-1)-1.
 \label{eq:count}
\end{align}
The $n-b$ term counts memory preparations, while $n-2b$ counts the CX chains. At level $\ell$, the tree emits $2^\ell$ and $2^{\ell+1}$ rotations. Each multiplexer with at least one control emits the same number of CX gates under the implementation's cyclic Gray-code construction. The sole zero-control rotation emits no CX, producing the final subtraction. These formulas count emitted logical gates prior to simplification, routing and native-gate conversion. They assume all cells are nonempty and the full tables are emitted, including rotations whose angle is zero. They are not measurements of compiled physical depth.

\begin{table}[htbp]
\caption{Analytic unoptimized gate counts at 24 wires. Large label sets increase the multiplexer cost even when width is unchanged.}
\label{tab:resources}
\centering\small
\begin{tabular}{rrrrr}
\toprule
Labels $K$ & Output $b$ & Memory & $R_y$ & CX\\
\midrule
2&1&23&26&24\\
4&2&22&31&28\\
6--8&3&21&42&38\\
9--16&4&20&65&60\\
77&7&17&398&390\\
\bottomrule
\end{tabular}
\end{table}

Table~\ref{tab:resources} illustrates the cost escalation with label cardinality. A 77-class flat output has 390 emitted CX gates at 24 wires, far more than a binary question at the same width. Some operations can be eliminated analytically because illegal subtrees are masked. A hierarchical grouping of labels may further reduce per-circuit depth but requires multiple evaluations and a distinct latency and error budget. The present flat tree is not a universal optimum for hardware. Recent efforts to improve hardware-aware circuits and error mitigation reinforce the need for resource reporting at the native-gate level \citep{temme17,cai23,takagi22,berg23,kim23,cross19}.

\subsection{Finite-shot confidence and noise}
Let the two largest ideal leaf probabilities have gap $\Delta>0$. By Hoeffding's inequality \citep{hoeffding63}, the probability that a particular empirical probability differs from its ideal value by at least $\varepsilon$ is at most $2e^{-2S\varepsilon^2}$. Applying a union bound to $K$ labels, a sufficient condition for preserving the ideal mode with probability at least $1-\delta$ is
\begin{equation}
 S\geq\frac{2}{\Delta^2}\log\frac{2K}{\delta}.
 \label{eq:shot}
\end{equation}
The conservative bound emphasizes the dependence on the decision margin rather than an arbitrary universal shot count. For $K=4$ and $\delta=0.05$, $\Delta=0.10$ requires at least 1016 shots under this bound; $\Delta=0.05$ requires 4061 shots. It is not a prediction of observed accuracy. If a hardware distribution $p_H$ differs from the ideal $p$ by TV $\epsilon_H$, the ideal margin decreases by at most $2\epsilon_H$. A sufficient condition for preserving the mode is $\Delta>2\epsilon_H$ before finite-shot sampling; if so, Eq.~\eqref{eq:shot} can be applied with the reduced gap. Thus, more shots cannot generally compensate for systematic hardware error. A multinomial TV concentration bound \citep{weissman03} is also useful for simulator audits (Appendix~\ref{app:stats}).

\subsection{Proposed physical-device protocol}
Physical execution is a follow-on experiment, not part of the current empirical record. The first stage should freeze the lexical encoder, parameters and decision cohort. The second should export parameter-bound circuits in a portable gate representation and compile them for the target coupling graph, reporting native one- and two-qubit gate counts, depth, measurement locations, layout and calibration timestamps. The third should evaluate identical circuits at multiple shot budgets on ideal simulation, calibrated noisy simulation and the device. Readout calibration can be used, provided that raw and corrected counts are both retained and calibration overhead is charged. Noise mitigation may amplify sampling variance and should not be assumed free \citep{nation21,takagi22,cai23}.

A binary or four-label subset is the appropriate starting point because the output tree is shallow and the shot burden is small. A predeclared hardware acceptance criterion could constrain the increase in TV and the decrease in paired accuracy relative to the ideal measured circuit, with intervals reflecting the finite cohort and repeated device runs. Circuit repetitions should span multiple calibration periods. For a 50-decision cohort at 1024 shots, a single ideal or device pass consumes 51,200 shots before mitigation; the full FastEval cohort consumes 307,200. Training on the physical QPU is not required for this first inference milestone. If hardware-aware retraining is later attempted, gradient estimation methods must be compatible with observable measurements \citep{schuldgrad19,stokes20,sweke20}. The computational resource allocation for emulation does not constitute approval for the physical processor.

\section{Discussion and Limitations}
The experiments reveal three distinct bottlenecks. First, lexical hashing cannot preserve all information encoded by a pretrained contextual model. Second, parity products constrain the reachable conditional distributions, particularly for many memory wires or unfavorable encodings. Third, large label spaces inflate circuit synthesis cost. The analytic recurrence makes the current family efficiently classically simulable; demonstrating a computational separation would require a materially different architecture or task, not simply a larger register. These limitations are consistent with broader concerns about encoding, trainability and classical comparisons in QML \citep{cerezo22,huang21data,bowles24,cerezosim25}.

The logistic link is not a comprehensive baseline. FastEval uses one fitted seed and 50 examples per task; the teacher is specialized for English typed workflows. The typed targets are teacher-generated, and aggregate reports cannot establish calibration, subgroup fairness or detailed errors. Simulator timings are not QPU wall time. The fixed-gate aggregates indicate weak prediction quality; missing paired reports prevent direct comparison with the bound-angle variant. End-to-end quantum inference, exhaustive teacher conversion, general-purpose reasoning and hardware advantage are not established.

Next steps are encoder and parity ablations, direct teacher-to-fixed-gate distillation, stronger classical baselines and independent human labels, with locality and gate budgets as validation constraints.

\begin{figure}[t]
\centering
\begin{tikzpicture}
\begin{axis}[width=0.72\linewidth,height=5.5cm,xlabel={Memory wires per cell},ylabel={Reachable interval width},xmin=1,xmax=32,ymin=0,ymax=1,xtick={1,8,16,24,32},ytick={0,.25,.5,.75,1},legend style={font=\scriptsize,at={(0.98,0.98)},anchor=north east,draw=none,fill=white},tick label style={font=\scriptsize},label style={font=\small},grid=major,grid style={gray!18}]
\addplot[navy,thick,domain=1:32,samples=32] {cos(deg(0.16))^x};\addlegendentry{$a=0.16$ rad}
\addplot[teal,thick,dashed,domain=1:32,samples=32] {cos(deg(0.35))^x};\addlegendentry{$a=0.35$ rad}
\addplot[orange,thick,dashdotted,domain=1:32,samples=32] {cos(deg(0.56))^x};\addlegendentry{$a=0.56$ rad}
\end{axis}
\end{tikzpicture}
\caption{Analytical design envelope for homogeneous cell angles: interval width $|\cos a|^{m_c}$ from Proposition~\ref{prop:exact}. These curves are theoretical examples, not fitted model results. Larger cells can limit confidence even before device noise.}
\label{fig:envelope}
\end{figure}
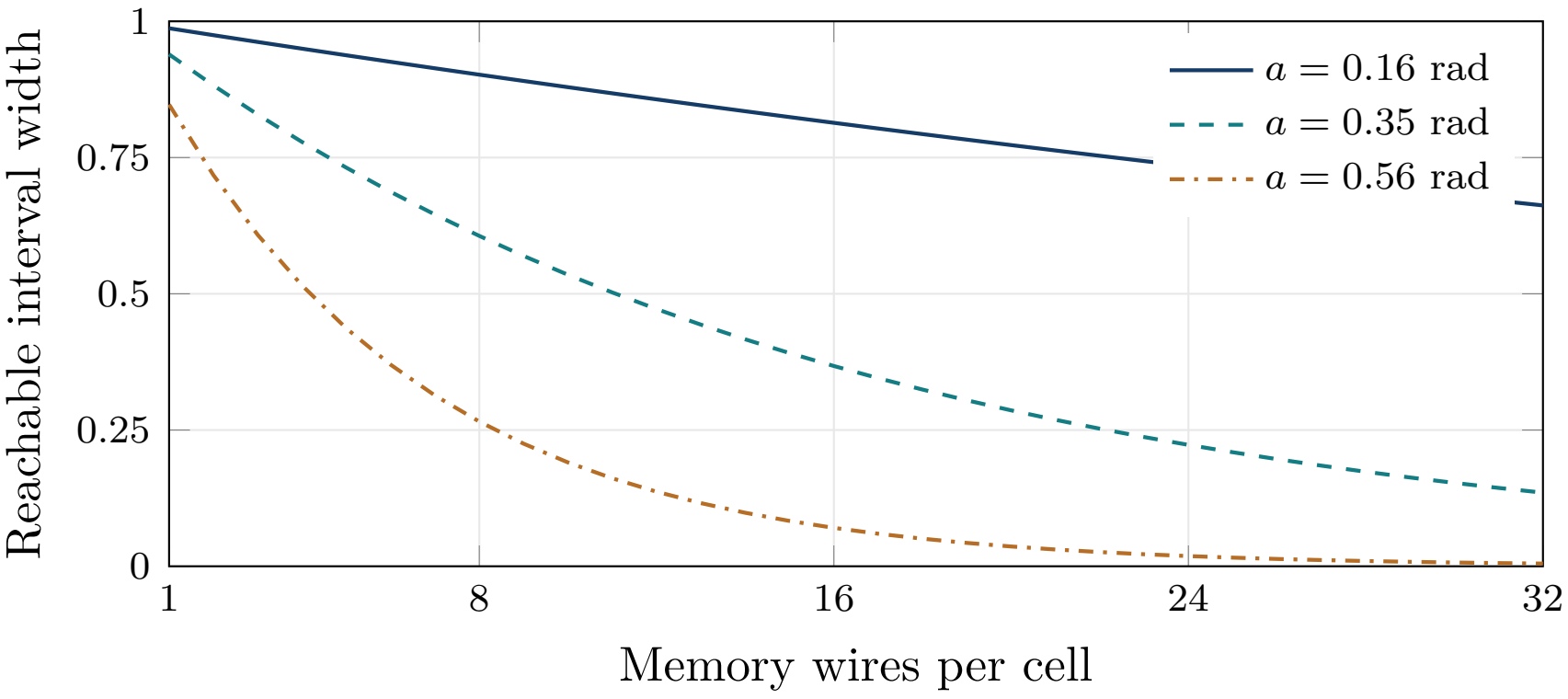

Figure~\ref{fig:envelope} illustrates the resource--expressivity trade-off implied by the circuit law. The goal is to select a small circuit that preserves the required target probabilities, rather than maximize the number of qubits.

\paragraph{From typed decisions to generation.} The output-interface principle can next be investigated with small autoregressive teachers such as Qwen3.5-0.8B \citep{qwen35}. A possible staged design is to distill constrained next-token or routing distributions before attempting unrestricted generation, then study recurrent state or context handling and the cost of repeated circuit execution. Vocabulary-scale readout, semantic encoding, cumulative sampling error, autoregressive latency and classical host cost are additional challenges. The present experiments use Laya only; they do not establish generative-model conversion.

\section{Conclusion}
\qc{} provides a concrete interface-first route from pretrained decision intelligence to resource-constrained quantum circuits. Its schema-aware architecture, analytical distillation procedure and exact output law connect learning, circuit construction and terminal measurement in one auditable formulation. The simulator results establish construction and execution feasibility while quantifying the remaining behavior-retention gap; the fixed-gate variant defines a stricter target for future direct distillation. Practical utility must be established through stronger classical comparisons, improved semantic encoding and physical-device validation. Extending this approach to constrained generative interfaces is a subsequent milestone rather than a result of the present study.

\section*{Impact Statement}
Compact decision systems may eventually support resource-constrained classification and routing. However, the low diagnostic accuracies and unresolved calibration and subgroup behavior make the present prototype unsuitable for autonomous high-stakes decisions, including security incident response, financial approvals or customer-service escalations. Any deployment would require independent human evaluation, monitoring, abstention and fallback policies. Resource claims should incorporate classical preprocessing, simulation, measurement and device overhead. The work does not demonstrate a quantum advantage or readiness for operational use.

\section*{Software Availability}
The QCeNN-Laya implementation is available in the public QCeNN-QML repository at \url{https://github.com/vtavakkoli/QCeNN-QML}. The software release cited in this work is QCeNN-Laya v1.0.0 (\href{https://doi.org/10.5281/zenodo.25073044}{DOI: 10.5281/zenodo.25073044}) \citep{qcennlaya26}. The available code and the experimental evidence reported in this manuscript should be distinguished: the complete paired reports for the preliminary fixed-gate diagnostic are not available, and independent reproduction of the reported runs has not been established.

\section*{Acknowledgments}
The authors gratefully acknowledge the EuroHPC Joint Undertaking (EuroHPC JU) for granting access under the EuroHPC Quantum Access Pilot Call (project ID EHPC-QCP-2026Q03-050) to the Eviden Qaptiva quantum-emulation resources hosted by the Leibniz Supercomputing Centre (LRZ), Germany. The authors thank LRZ for providing access to the Qaptiva emulation infrastructure for preparatory benchmarking. Access to the physical Euro-Q-Exa quantum system remains subject to further benchmarking and a separate access decision; no physical quantum-device execution is reported in this work.

\bibliography{references}
\bibliographystyle{plainnat}
\clearpage
\appendix
\section{Derivation of the conditional law and exact simulation}\label{app:proof}
For a memory cell, the initial $R_y(a_j)|0\rangle$ states have computational-basis probabilities $\Prb(Z_j=1)=\sin^2(a_j/2)$ and $\Prb(Z_j=0)=\cos^2(a_j/2)$. Since preparation is a product state, the random variables $Z_j$ are independent for the purpose of terminal measurement. The CX chain is a computational-basis permutation. Its last wire equals the parity $B=\bigoplus_{j\in C_\ell} Z_j$. For an ideal free branch, the output receives $R_y(\theta)$ followed by $R_y(\pi)$ if $B=1$. The rotations share an axis and therefore compose additively. Thus $\Prb(Y_\ell=1\mid B=0,u)=\sin^2(\theta/2)$ and $\Prb(Y_\ell=1\mid B=1,u)=\cos^2(\theta/2)$. The parity expectation is $\E[(-1)^B]=\prod_j\E[(-1)^{Z_j}]=\prod_j\cos(a_j)=v_\ell$, hence $\Prb(B=0)=(1+v_\ell)/2$. The new cell is disjoint from all earlier cells, so its parity is independent of the prior prefix in the diagonal measurement law. Averaging the two cases gives
\[
 \Prb(Y_\ell=1\mid u)=\frac{1+v_\ell}{2}\sin^2\frac{\theta}{2}+\frac{1-v_\ell}{2}\cos^2\frac{\theta}{2}=\frac{1-v_\ell\cos\theta}{2}.
\]
To justify the diagonal argument despite coherent controls, expand the circuit state in the memory computational basis. Distinct original memory strings remain distinct after the reversible parity permutation. They are orthogonal and are traced out by the answer-register measurement. Within a fixed memory string, each output prefix is a distinct computational-basis path; subsequent controlled rotations do not recombine prefixes. The leaf probability is the product of conditional branch probabilities. Legal-label normalization follows by induction: each reachable parent transfers its entire mass to its children, and when the right child is illegal all mass goes left. The memory visibility cost is $O(n)$; summing the costs of the complete binary levels gives $\sum_{\ell=0}^{b-1}2^\ell=2^b-1=O(K)$. Computing the conditional recurrence does not require a statevector of length $2^n$. The attainable interval follows from $\cos\theta\in[-1,1]$. This proves Proposition~\ref{prop:exact}. The full angle-binding cost must be added to the recurrence cost: the shared FastEval binder costs $O(dK)$ for dense node features, and the fixed-gate variant requires only the deterministic input fold and branch offsets.

An exact classical sampler for this restricted circuit can sample each memory bit with probability $\sin^2(a_j/2)$, compute its parity, draw an independent Bernoulli with parameter $\sin^2(\theta_{\ell u}/2)$, XOR with the parity for free branches, and append the resulting output bit. A masked branch appends zero. This yields the same ideal output law and $O(Sn)$ sampling cost without representing all amplitudes. Direct sampling from the analytic leaf probabilities is also possible. The existence of these simulators excludes a claim of exponential sampling advantage for this gate family.

\section{Proof of the optimal attainable target}\label{app:projection}
Fix an input, a legal target distribution $d$, and the cell visibilities. For each free node with target parent mass $m>0$, write its target conditional split as $r^*$. The chain rule of relative entropy on the binary prefix tree gives
\[
D_{\mathrm{KL}}(d\|p)=\sum_{\ell,u:\,m_{\ell u}>0}^{\mathrm{free}}m_{\ell u}\,\mathrm{kl}(r^*_{\ell u}\|r_{\ell u}).
\]
To see this, expand the logarithm of each leaf probability ratio as a sum of logarithms of branch ratios and collect the descendant target masses. Masked nodes contribute zero because both distributions send all mass to the legal child. Terms with zero target parent mass are zero; impossible positive target mass under $p$ yields infinite divergence, with the usual extended-real conventions. For $r\in(0,1)$ the derivative of binary KL with respect to the second argument is $(r-r^*)/[r(1-r)]$. Therefore its minimum on a closed reachable interval is attained by clipping $r^*$ to that interval, including endpoints by continuity where finite. Proposition~\ref{prop:exact} supplies the interval and the independent-rotation assumption permits simultaneous attainment of all clipped splits. This proves Proposition~\ref{prop:projection}. If $v=0$, the interval is the singleton $\{1/2\}$ and any angle gives the same split. The result is a per-input lower bound for any shared angle predictor at the same visibilities; it makes no claim that the fitted predictor attains the bound.

\paragraph{Practical design implication.} For a free branch with $m_c$ identical encoding angles $a$, the reachable interval has width $|\cos a|^{m_c}$. At $a=0.35$ radians this width is approximately $0.606$ for eight wires and $0.135$ for 32 wires (analytical examples, not measured results). Resource selection should therefore jointly constrain native circuit cost and the target projection error rather than maximizing width alone.

\section{Statistical checks and evidence accounting}\label{app:stats}
For FastEval, the paired correctness matrix derived from the reported discordant counts is shown below. The exact test uses only discordant pairs and is conditional on their total; it does not require estimating a separate accuracy variance for each model. The reported approximate confidence interval uses the per-item difference $D\in\{-1,0,1\}$, $\bar D=4/300$ and standard error $\sqrt{(22/300-\bar D^2)/300}\approx0.01562$. A sample of 300 is too small to make reliable task-specific claims. The six task cohorts each have equal size, so the reported micro-average and unweighted macro-average agree.
\begin{center}
\begin{tabular}{lrrr}\toprule
 & Classical correct & Classical incorrect & Total\\\midrule
Quantum correct &57&13&70\\
Quantum incorrect &9&221&230\\\midrule
Total &66&234&300\\\bottomrule
\end{tabular}
\end{center}
A multinomial concentration inequality provides $\Prb(\TV(\hat p,p)>\varepsilon)\leq (2^K-2)e^{-2S\varepsilon^2}$ for independently sampled ideal measurements. The fixed-gate launcher uses the conservative threshold $\varepsilon=\sqrt{(K\log 2+\log(M/0.01))/(2S)}$ for $M$ decisions, a family-wise check of measured versus exact distributions. The threshold is a simulator-consistency criterion, not a model-quality criterion; a poor classifier may pass it. For the margin bound in Eq.~\eqref{eq:shot}, a strict inequality in the simultaneous deviation bound preserves a unique argmax; a measured tie is treated as an abstention. For hardware distributions, $|p_H(y)-p(y)|\leq\TV(p_H,p)$ for every individual event, yielding the reduced-margin guarantee.

\section{Implementation details and reproducibility checklist}
\begin{center}
\begin{tabular}{p{0.24\linewidth}p{0.68\linewidth}}\toprule
Component & Configuration recorded by the reference protocol\\\midrule
Teacher & Laya Typed-Decisions, pinned revision \texttt{4d97aac55f30519d9a992}\allowbreak\texttt{818523e81cd33eedc94}.\\
Lexical hash & Signed BLAKE2b, canonical JSON, byte trigrams, word unigrams and adjacent word pairs; normalization by maximum of one and L2 norm.\\
Typed pilot & 24 wires; 64 training, 12 validation, 8 test cases per workflow initially; 240 train per workflow in disjoint confirmation; 1,024 draws per decision; subset Aer checks.\\
FastEval & 384 ARC train, 64 ARC validation, 300 test items, seed 12345; 24/28/32 candidate widths; selected 24; 513 fitted coefficients; 1,024 Aer MPS shots per test question.\\
Regularization & Weighted ridge with candidate penalties 0.01, 0.1, 1; validation cross-entropy selection; 50:50 teacher/gold targets for FastEval.\\
Fixed-gate core & Default 30 Adam epochs, batch size 128, learning rate 0.03; 24/28/32 candidate widths; 50 test cases per task; 1,024 Aer shots. Preliminary operator-reported gold accuracies in Table~\ref{tab:fixed}; full paired reports unavailable.\\
Resource records & Reference CPU FastEval run: four CPU slots; timing by stage. GPU-equipped emulation environment available separately. No QPU measurements.\\
Artifacts & Cohort manifest, dataset revisions, teacher cache, frozen weights, predictions, raw shot counts, exact probabilities and resource reports are required for independent reproduction.\\
\bottomrule\end{tabular}
\end{center}
The reference repository provides an executable launcher for each protocol. For independent reproduction, the exact source commit, dependency versions, dataset revisions, checkpoint and prediction hashes, and the archived reports should accompany the public research artifacts. The paper does not represent that the original runs were independently replicated in preparing the manuscript. A physical-device protocol should additionally retain the native transpiled circuit, coupling map, calibration snapshot, backend identifier, execution timestamps and raw counts; mitigation results must be accompanied by raw results and additional resource usage.

\section{Layerwise synthesis of the quantum decision core}\label{app:layers}
The following factorization specifies the implemented gate construction, rather than a hypothetical replacement of every Transformer block. Let $m=n-b$, $o_\ell$ be the output wire at level $\ell$, and $c_{\ell,1},\ldots,c_{\ell,m_\ell}$ the disjoint memory wires in that cell. Define the following operators (products act right to left):
\begin{align}
 E_\ell(x)&=\bigotimes_{j\in C_\ell}R_y(a_j(x)),\\
 V_\ell&=\mathrm{CX}_{c_{\ell,m_\ell-1},c_{\ell,m_\ell}}\cdots\mathrm{CX}_{c_{\ell,1},c_{\ell,2}},\\
 A_\ell&=\sum_{u=0}^{2^\ell-1}|u\rangle\langle u|_{o_{<\ell}}\otimes R_y(f_{\ell u}\theta_{\ell u})_{o_\ell},\\
 M_\ell&=\sum_{u=0}^{2^\ell-1}\sum_{z=0}^1|u,z\rangle\langle u,z|_{o_{<\ell},c_{\ell,m_\ell}}\otimes R_y(\pi z f_{\ell u})_{o_\ell},\\
 U(x)&=\left(M_{b-1}A_{b-1}V_{b-1}E_{b-1}\right)\cdots\left(M_0A_0V_0E_0\right),
\end{align}
where $f_{\ell u}$ is one for a legal upper child and zero otherwise. The empty-prefix and single-wire cases reduce to a single rotation and identity parity chain, respectively. All operators act as identities on unused wires. The compiled implementation uses uniformly controlled $R_y$ tables and cyclic Gray-code CX synthesis, not classical prefix selection. The final answer register is measured once per shot; the unmeasured memory register is traced out. The independently parameterized preparation and branch rotations are optimized on the host. The deterministic feature fold is not a quantum layer. The layered design combines established primitives into a schema-aware readout architecture; novelty at the level of the complete composition requires comparison with related structured circuits and ablations, and is not evidence that the elementary operations are new.

\paragraph{Per-layer resource accounting.} At level $\ell$, preparation emits $m_\ell$ rotations, parity emits $m_\ell-1$ CX gates, and the two multiplexers emit $3\cdot2^\ell$ rotations and $3\cdot2^\ell-\mathbf{1}_{\ell=0}$ CX gates. Summing recovers Eq.~\eqref{eq:count}. For the fixed-gate variant the allocated trainable scalar count is $(n-b)+(2^b-1)$, with inactive masked branch parameters. For FastEval, the learned classical angle map contains 513 coefficients shared across branches; those are not 513 independent quantum gate parameters.

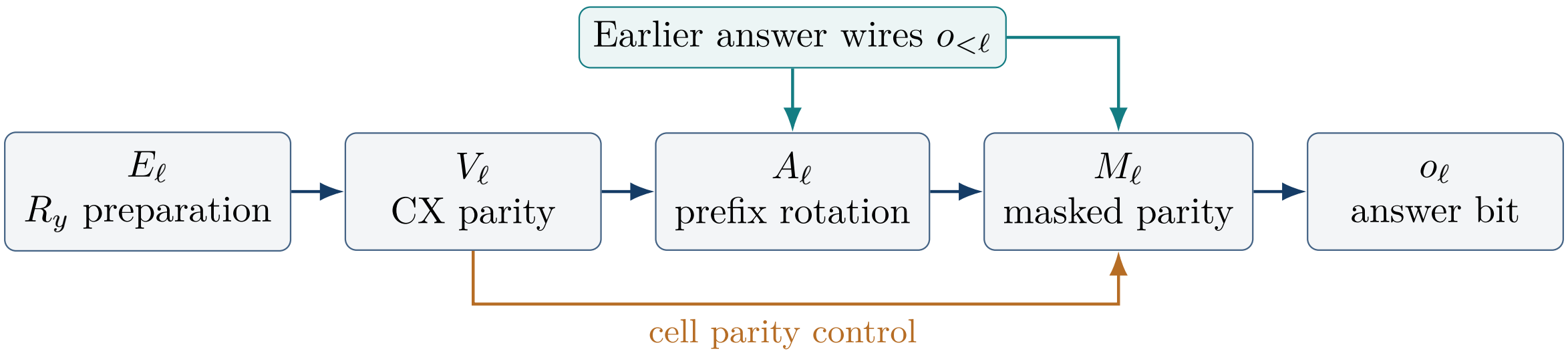
\begin{center}
\resizebox{0.97\linewidth}{!}{%
\begin{tikzpicture}[font=\small,>=Latex, node distance=5mm,
 stage/.style={draw=navy!80,fill=navy!5,rounded corners=3pt,align=center,minimum height=11mm,minimum width=24mm,inner sep=5pt},
 flow/.style={->,thick,draw=navy}]
\node[stage] (e) {$E_\ell$\\$R_y$ preparation};
\node[stage,right=of e] (v) {$V_\ell$\\CX parity};
\node[stage,right=of v] (a) {$A_\ell$\\prefix rotation};
\node[stage,right=of a] (m) {$M_\ell$\\masked parity};
\node[stage,right=of m] (out) {$o_\ell$\\answer bit};
\draw[flow] (e)--(v);\draw[flow] (v)--(a);\draw[flow] (a)--(m);\draw[flow] (m)--(out);
\node[draw=teal,rounded corners=3pt,above=6mm of a,fill=teal!8] (prefix) {Earlier answer wires $o_{<\ell}$};
\draw[->,teal,thick] (prefix.south)--(a.north);
\draw[->,teal,thick] (prefix.east)-|(m.north);
\draw[->,orange,thick] (v.south) -- ++(0,-0.5) -| node[pos=.24,below,font=\footnotesize] {cell parity control} (m.south);
\end{tikzpicture}}

\small Logical construction of one answer level: memory preparation and parity remain coherent while the prefix selects the output rotation. Repeat for all $b$ levels; measure the answer wires only after the final level. This diagram is a logical block representation, not a native hardware schedule.
\end{center}

\section{Additional operator-reported FastEval snapshot}
An earlier operator table lists 50 questions per dataset with the same student accuracies as the documented CPU reference, but different teacher values on PIQA and German MMMLU. Its run identifier and paired predictions were not available. The snapshot is preserved below for provenance, without pooling it with or replacing the documented reference. The discrepancy must be resolved from the original reports before drawing comparative conclusions.
\begin{center}
\begin{tabular}{lrrr}\toprule
Dataset & Teacher (\%) & Quantum (\%) & Classical (\%)\\\midrule
MMLU-Pro &14&12&12\\
PIQA &62&54&54\\
MMMLU-DE &26&36&36\\
MMLU-Redux-OK &28&14&12\\
C-Eval &22&16&12\\
SuperGPQA &14&8&6\\\bottomrule
\end{tabular}
\end{center}

\section{Further experimental design (not yet executed)}
A stronger evaluation should freeze the task split and evaluation rules before training. First, compare lexical hashing against a fixed semantic encoding and an entirely classical model with the same representation; report the added inference cost of each encoder. Second, compare the quantum-link student to its exact classical implementation and to independently tuned logistic, sparse linear, small neural and tree-based baselines. Third, remove or disable the parity controls while matching the number of learned parameters to identify the contribution of the parity feature. Fourth, compare widths and the number of outputs under a native two-qubit gate constraint. Fifth, repeat independent training and shot seeds, quantify paired task-level intervals, calibration and performance on underrepresented labels, and assess out-of-domain degradation. Sixth, submit a frozen binary or four-label cohort to a physical device, report raw and mitigated distributions, and compare them with both noiseless and noise-aware simulation. None of these proposed experiments is included as a completed result.
\end{document}